\documentclass{ws-jai}
\pdfpagewidth=\paperwidth
\pdfpageheight=\paperheight
\usepackage[flushleft]{threeparttable}
\usepackage{ws-rotating}
\usepackage{xcolor}
\usepackage[verbose,hypertexnames=false]{hyperref}
\hypersetup{pdftitle={The Mauritius Small Array: A Four-Element L-Band Interferometer and Beamformer Built from Repurposed Satellite Dishes},pdfauthor={P. Akumu et al.},colorlinks=false,allbordercolors=blue,pdfborderstyle={/S/U/W 1}}

\graphicspath{{figures/}}

\makeatletter
\def\wsdraftnote{\strut}
\def\catchline#1#2#3#4#5{\def\@clinebuf{\catchlinefont
  \noindent Preprint of an article submitted for consideration in
  Journal of Astronomical Instrumentation\par
  \noindent \copyright\ 2026 World Scientific Publishing Company,
  \url{https://www.worldscientific.com/worldscinet/jai}\par}}
\makeatother

\begin{document}

\markboth{P. Akumu et al.}{The Mauritius Small Array}

\catchline{}{}{}{}{}

\title{The Mauritius Small Array: A Four-Element L-Band Interferometer\\
and Beamformer Built from Repurposed Satellite Dishes}

\author{P. Akumu$^{1,\dag}$, A. K. Forson$^{1}$, N. Heeralall-Issur$^{1}$, A. A. Deshpande$^{2}$, E. Varenius$^{3}$, K. Golap$^{4}$, P. Wilkinson$^{5}$ and R.~Lollchund$^{1}$}

\address{
$^{1}$Department of Physics, Faculty of Science, University of Mauritius,
R\'eduit 80837, Mauritius, [palakumu@gmail.com]\\
$^{2}$Department of Space, Planetary \& Astronomical Sciences \& Engineering (SPASE),
Indian Institute of Technology, Kanpur-208016, India\\
$^{3}$Department of Space, Earth and Environment, Chalmers University of Technology, Onsala, Sweden\\
$^{4}$National Radio Astronomy Observatory, USA\\
$^{5}$School of Physics and Astronomy, University of Manchester, UK\\
}

\maketitle

\corres{$^{\dag}$Corresponding author.}

\begin{abstract}
The Mauritius Small Array (MSA) is a four-element L-band interferometer at the
site of the former Mauritius Radio Telescope. It uses four 2.4-m offset
reflectors, repurposed from C-band satellite communication, on a 64-m east--west
line. We describe the receiver system that turns these dishes into a
phase-coherent interferometer and beamformer, and its commissioning. A
two-stage superheterodyne front end with a GPS-disciplined local oscillator
converts the 1350--1600~MHz band to an intermediate frequency near 320~MHz. The
digital back end is built on a field-programmable gate array (FPGA) board and has two modes. The wide-band mode channelizes 250~MHz into 1024 channels and forms correlations and beams on the FPGA, with integrations from seconds down to 1~ms. The narrow-band mode decimates a band of 2 to 16~MHz on the FPGA and streams complex samples to a graphics processing unit (GPU), which channelizes, beamforms, and correlates them in real time. With fringe stopping on the FPGA, the residual delays vary by at most 1.6~ns over a 50$^{\circ}$ solar track. A solar drift scan gives a primary-beam width of 4.94$^{\circ}$ and the predicted 1.5$^{\circ}$ fringe spacing. Galactic neutral hydrogen is detected in the 2-, 4-, and 8-MHz narrow-band configurations, and wide-band visibilities give a solar diameter of 29.2$^{\prime}$ with a limb-brightened model. Earth-rotation synthesis images from 5-h tracks in a 16-MHz configuration, with the antenna phases
self-calibrated on the field, detect Centaurus~A at 50 times the image noise and
at its catalog declination, and the H\,\textsc{ii} region G333.6$-$0.2 in two tracks with different phase centers.
\end{abstract}


\section{Introduction}
\label{pa:sec:intro}

The Square Kilometre Array (SKA), under construction in South Africa and
Australia, will be the largest radio telescope in the world \cite{dewdney2009}.
Its precursors include MeerKAT \cite{booth2012} and the Australian SKA
Pathfinder \cite{schinckel2012}. The African Very Long Baseline Interferometry
Network (AVN) aims to build radio astronomy skills and infrastructure in the
African SKA partner countries, which include Mauritius \cite{loots2015}.

Mauritius has a history of radio astronomy dating back to the early 1990s, when the Mauritius Radio Telescope (MRT) was constructed. It was a synthesis telescope that surveyed the southern sky at 151.5~MHz \cite{golap1998} and was also used for pulsar studies \cite{heeralall2002}. The MRT has since been decommissioned, leaving its site at Bras d'Eau without an operating instrument.

The Mauritius Small Array (MSA) re-establishes radio astronomical observations
at the MRT site. It uses four 2.4-m offset reflectors, originally built for C-band satellite communication on an east--west line with a purpose built mount \cite{forson2025design}. The array
operates at L-band, from 1350 to 1600~MHz, a band that contains the 21-cm line
of neutral hydrogen (H\,\textsc{i}) at 1420.4~MHz. Its science targets are
Galactic H\,\textsc{i}, the Sun, and bright radio transients. The array also
serves as a training instrument for the AVN.

Small dishes in a sparse array set the design constraints. The primary beam is
about 5$^{\circ}$ wide, so a single pointing covers a large area of sky, but the
collecting area is small. Only the Sun gives high signal-to-noise visibilities in
short integrations. The instrument therefore needs a low-noise receiver,
flexible channelization, and a calibration scheme that does not rely on bright
point-source calibrators. We built the receiver from commercial radio-frequency (RF) components
and from the open-source hardware and tools of the Collaboration for
Astronomy Signal Processing and Electronics Research (CASPER)
\cite{hickish2016}. The digital back end uses the Smart Network ADC Processor
(SNAP) board, developed for the Hydrogen Epoch of Reionization Array
\cite{deboer2017}. The SNAP combines analog-to-digital converters (ADCs) with a
field-programmable gate array (FPGA). A host computer with a graphics processing
unit (GPU) completes the back end.

This paper describes the design and commissioning of the MSA receiver system.
Section~\ref{pa:sec:array} describes the site and the array.
Sections~\ref{pa:sec:frontend} and~\ref{pa:sec:backend} describe the analog
front end and the two modes of the digital back end.
Section~\ref{pa:sec:calibration} presents the delay and phase calibration.
Section~\ref{pa:sec:observations} presents the commissioning observations,
including the first synthesis images, and
Sec.~\ref{pa:sec:discussion} discusses the limitations and the planned
improvements.

\section{The Array}
\label{pa:sec:array}

\subsection{Site}
\label{pa:sec:site}

\begin{figure}[t]
\centerline{\includegraphics[width=\textwidth]{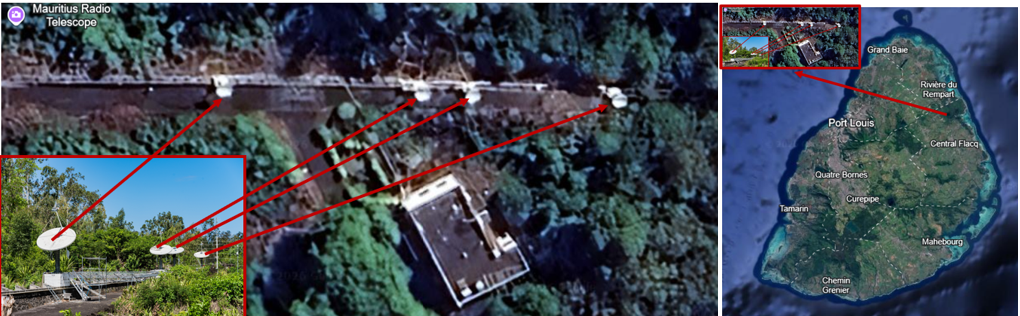}}
\vspace{8pt}
\caption{Location of the MSA at Bras d'Eau, Mauritius (20.14$^{\circ}$~S,
57.73$^{\circ}$~E). Left: satellite view of the four antennas on the east--west
line of the former MRT platform, with their distances from the eastern antenna,
and the receiver building to the south. Right: location of the site on the
island. Satellite imagery: Google Earth.}
\label{pa:fig:site}
\alttext{Satellite image of the four MSA antennas on an east--west line with the
receiver building to the south, and an inset map of Mauritius marking the site
on the northeast coast.}
\end{figure}

The MSA is located at the former MRT site at Bras d'Eau, on the northeast coast
of Mauritius (Fig.~\ref{pa:fig:site}). It lies at latitude 20.139$^{\circ}$~S
and longitude 57.726$^{\circ}$~E, at an altitude of about 41~m. The site is
within the Bras d'Eau National Park and is surrounded by forest. The trees limit
the unobstructed sky to elevations above about 60$^{\circ}$ to the north and
south. Sources at declinations between about $+10^{\circ}$ and $-50^{\circ}$ can
therefore be observed near transit. The view along the array line, to the east
and west, is open, so a source can be followed for several hours on either side
of transit. At this latitude, the Galactic Center transits 9$^{\circ}$ from the
zenith.

\subsection{Antennas and configuration}
\label{pa:sec:configuration}

Each antenna is a 2.4-m offset parabolic reflector on an altitude--azimuth
mount. Each has a single-polarization L-band feed and its own tracking
controller. The antennas are labeled A to D from east to west, at positions of
0, 24, 32, and 64~m west of antenna A. They form six baselines from 8 to 64~m
(Table~\ref{pa:tab:baselines}). The two 32-m baselines, AC and CD, are
redundant, so the array samples five distinct spacings. The signal of each
antenna is carried to the receiver building on a 67-m low-loss coaxial cable.
The building houses the laboratory stage of the receiver, the digital back end,
the tracking controllers, and the host computer.

\begin{wstable}[t]
\caption{Baselines of the MSA. The length in wavelengths, $b/\lambda$, and the
fringe spacing, $\lambda/b$, are given at 1420.4~MHz ($\lambda=0.211$~m).}
\label{pa:tab:baselines}
\begin{tabular}{@{}lccc@{}}
\toprule
Baseline & Length $b$ (m) & $b/\lambda$ & Fringe spacing $\lambda/b$ \\
\colrule
BC & \phantom{0}8 & \phantom{0}37.9 & 1.51$^{\circ}$ \\
AB & 24 & 113.7 & 0.50$^{\circ}$ \\
AC & 32 & 151.6 & 0.38$^{\circ}$ \\
CD & 32 & 151.6 & 0.38$^{\circ}$ \\
BD & 40 & 189.5 & 0.30$^{\circ}$ \\
AD & 64 & 303.2 & 0.19$^{\circ}$ \\
\botrule
\end{tabular}
\end{wstable}

When the four antenna voltages are phased toward $l=0$ and summed with equal
weights, the power response to a point source at east--west direction cosine
$l$ is \cite{thompson2017,vanveen1988}
\begin{equation}
P(l)=A(l)\left|\sum_{k}e^{\,j2\pi x_k l/\lambda}\right|^{2}
=A(l)\left[4+2\sum_{i<j}\cos\left(\frac{2\pi b_{ij}l}{\lambda}\right)\right],
\label{pa:eq:beam}
\end{equation}
where $x_k$ are the antenna positions, $b_{ij}$ are the baseline lengths, and
$A(l)$ is the primary beam. The longest baseline sets the width of the main
lobe, $\lambda/b_{\max}\approx0.19^{\circ}$ at 1420~MHz. All antenna positions
are multiples of 8~m, so the array factor repeats every
$\lambda/8\,\mathrm{m}\approx1.5^{\circ}$. The beam is therefore a comb of lobes
separated by about 1.5$^{\circ}$ within the 5$^{\circ}$ primary beam. The back
end forms this beam in two ways: by summing the phase-corrected antenna
voltages (the reference-antenna beam), and by summing the phase-corrected
cross-correlations of the six baselines (the baseline beam). The two have the
same fringe structure.

\section{Analog Front End}
\label{pa:sec:frontend}

\subsection{Requirements}
\label{pa:sec:requirements}

The first-stage low-noise amplifier (LNA), a Mini-Circuits ZX60-P162LN+, has a
noise figure (NF) of 0.5~dB, or 36.6~K. The sky background, ground spillover, and
losses before the LNA add about 20~K at 1.4~GHz \cite{burke2019}. The design
system temperature is therefore $T_{\mathrm{sys}}=56.6$~K. We estimate the
effective area of each antenna as 2.71~m$^{2}$, or 60\% of the geometric area,
allowing for a 10-dB edge taper and 22\% ground spillover \cite{marr2016}. By
the radiometer equation \cite{wilson2009}, the 3$\sigma$ detection limit in 1~s over 250~MHz is
10.9~Jy for one antenna, 5.5~Jy for the incoherent sum of the four antennas,
and 2.7~Jy for the coherent beam. In a single 244-kHz channel, the limits are
350, 175, and 88~Jy.

A survey of the site from 10~MHz to 3~GHz, made with a Yagi antenna, measured an
isotropic interference power of $-86.4$~dBm in the 250-MHz band. This is about
11~dB above the cold-sky system noise of $-97.1$~dBm. Each bit of an
ADC adds about 6~dB of dynamic range, so two bits
are needed for the radio-frequency interference (RFI) and three for the
astronomical signal \cite{bianchi2008}. The 8-bit HMCAD1511 ADCs of the SNAP
board leave headroom for changes in the RFI. Placing three bits of the 2-V ADC
range on the system noise requires an analog gain of at least 61~dB.

\subsection{Signal chain}
\label{pa:sec:chain}

\begin{figure}[t]
\centerline{\includegraphics{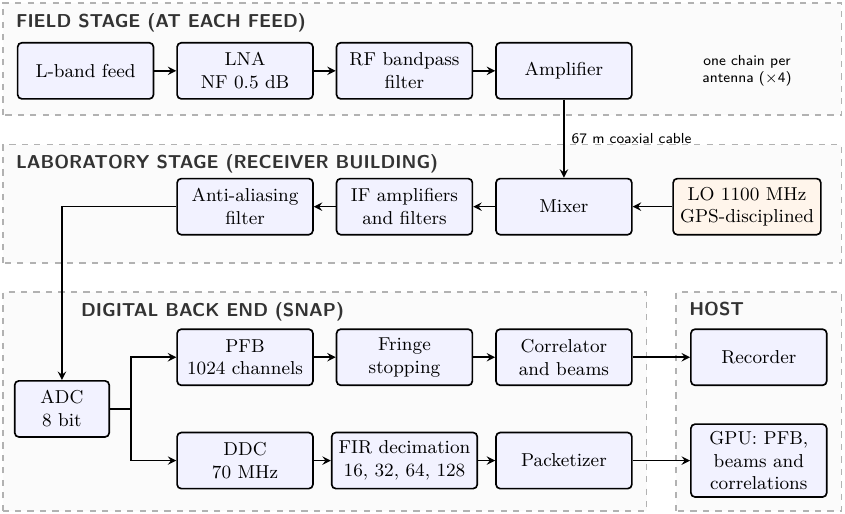}}
\vspace{8pt}
\caption{Signal chain of one antenna of the MSA. The field stage at the feed
and the laboratory stage in the receiver building form a two-stage
superheterodyne receiver. The four chains share one LO. The SNAP board runs one
of two FPGA designs. In the wide-band design (upper row), the IF is sampled at
500~MHz and channelized, phased, correlated, and beamformed on the FPGA; the
products are read over 1~Gb Ethernet or streamed over 10~Gb Ethernet. In the
narrow-band design (lower row), the IF is sampled at 250~MHz, downconverted, and
decimated, and the complex samples are streamed over 10~Gb Ethernet to the GPU,
which channelizes, beamforms, and correlates them.}
\label{pa:fig:system}
\alttext{Block diagram with three dashed regions. Field stage: feed, LNA, RF
filter, amplifier. Laboratory stage: mixer fed by a 1100 MHz LO, IF amplifiers
and filters, anti-aliasing filter. Digital back end: an ADC feeding two rows,
PFB, fringe stopping, and correlator to a recorder; and DDC, FIR decimation, and
packetizer to a GPU.}
\end{figure}

The HMCAD1511 is linear only up to about 650~MHz, so the band is downconverted
before sampling. The receiver is a two-stage superheterodyne
\cite{armstrong1924}, shown in Fig.~\ref{pa:fig:system}. The field stage, at
each feed, contains the LNA, an RF bandpass filter centered at 1450~MHz, and a
second amplifier. Placing the LNA at the feed prevents the cable loss from
degrading the noise figure. The laboratory stage, in the receiver building,
provides further gain, the mixer, the intermediate-frequency (IF) filters, and
the anti-aliasing filters.

The local oscillator (LO) is a phase-locked synthesizer at 1100~MHz,
referenced to a 10-MHz clock disciplined by the Global Positioning System
(GPS). Its output is amplified, filtered,
and split four ways, so that all four chains are downconverted coherently. The
filter reduces the second harmonic to $-48.8$~dBm, against 10.5~dBm for the
fundamental. The mixer uses low-side injection, which places the H\,\textsc{i}
line at an IF of 320~MHz. The image band lies below the LO and is attenuated by
about 46~dB by the RF filter. The measured IF passband extends from about 220 to
480~MHz at the 3-dB points. Two anti-aliasing filters select the band for the
two sampling rates of the back end: the second Nyquist zone (250--500~MHz) for
sampling at 500~MHz, and the third zone (250--375~MHz) for sampling at 250~MHz.
Within the 250-MHz band of the wide-band mode, the RF filter sets the passband:
1373--1527~MHz at the 3-dB points, with the power outside it about 33~dB lower
(Fig.~\ref{pa:fig:bandshapes}).

The total gain, measured with a calibrated test signal at the receiver input, is
about 95~dB, well above the 61-dB minimum. With the input terminated, the noise
floor at the output is about $-125$~dBm, and a 1420-MHz test tone remains
clearly visible at $-120$~dBm. Table~\ref{pa:tab:frontend} summarizes the front
end.

\begin{wstable}[t]
\caption{Parameters of the analog front end.}
\label{pa:tab:frontend}
\begin{tabular}{@{}ll@{}}
\toprule
Parameter & Value \\
\colrule
RF band & 1350--1600~MHz, single polarization \\
First-stage LNA & Mini-Circuits ZX60-P162LN+, NF 0.5~dB (36.6~K) \\
Design system temperature & 56.6~K \\
Effective area per antenna & 2.71~m$^{2}$ \\
Field-to-laboratory cable & 67~m low-loss coaxial cable \\
Local oscillator & 1100~MHz, GPS-disciplined, low-side injection \\
IF passband (3~dB) & 220--480~MHz \\
Image-band attenuation & $\approx46$~dB \\
Total gain & $\approx95$~dB (required: $\geq61$~dB) \\
\botrule
\end{tabular}
\end{wstable}

\section{Digital Back End}
\label{pa:sec:backend}

\subsection{Hardware}
\label{pa:sec:hardware}

The SNAP board carries three HMCAD1511 8-bit ADC chips, an on-board
sampling-clock synthesizer, and two SFP+ ports for 10~Gb Ethernet. A Raspberry
Pi on the board programs and controls it over Ethernet. The designs are built in
MATLAB Simulink with the CASPER toolflow (MATLAB 2018a and Vivado 2019.1.1) and
controlled from Python with the \texttt{casperfpga} library \cite{hickish2016}.
The toolflow generates the ADC and Ethernet interfaces and the timing
constraints, so only the signal processing has to be designed.

The host computer has an Intel Core i9-9900KF processor, an NVIDIA TITAN~V GPU,
an Intel 82599ES dual-port 10~Gb Ethernet adapter, and an NVMe drive that
records at up to 3~GB\,s$^{-1}$. In a loop-back test between the two ports, the
link reached the 10~Gb\,s$^{-1}$ line rate for packets of 2560~bytes and
larger. The Python receiver handled about $1.2$--$1.7\times10^{5}$ packets per
second, nearly independent of packet size. It is therefore limited by the packet
rate, not the byte rate, and the SNAP sends large packets of 8200~bytes, for
which the receiver reaches about 8~Gb\,s$^{-1}$.

The back end has two FPGA designs, one for each observing mode, which are
compared in Table~\ref{pa:tab:modes}.

\begin{wstable}[t]
\caption{Observing modes of the digital back end.}
\label{pa:tab:modes}
\begin{tabular}{@{}lll@{}}
\toprule
 & Wide band & Narrow band (16 / 8 / 4 / 2~MHz) \\
\colrule
Sampling & 500~MHz, second Nyquist zone & 250~MHz, third Nyquist zone \\
Digitization & Two interleaved ADC chips & One ADC chip \\
Bandwidth & 250~MHz & 15.625 / 7.8125 / 3.90625 / 1.953125~MHz \\
Channelization & FPGA, 16-tap PFB & GPU, 8-tap PFB, oversampled $\times2$ \\
Channels & 1024 $\times$ 244.14~kHz & 1024 $\times$ 15.26 / 7.63 / 3.81 / 1.91~kHz, \\
 & & or 4096 (Sec.~\ref{pa:sec:gpu}) \\
Products & 4 autocorrelations, 6 cross-correlations, & 4 autocorrelations, 6 cross-correlations, \\
 & 2 beams & 2 beams \\
Integration & 2~s (1~GbE) or 0.9994~ms (10~GbE) & 1-s batches (0.5~s at 16~MHz), 3~s by default \\
Data to host & 74~kB\,s$^{-1}$ or 49~MB\,s$^{-1}$ & 500 / 250 / 125 / 62.5~MB\,s$^{-1}$ \\
\botrule
\end{tabular}
\end{wstable}

\subsection{Wide-band mode}
\label{pa:sec:wideband}

In the wide-band mode, the IF is sampled at 500~MHz. The four inputs are
digitized by two ADC chips in interleaved mode, and their alignment is
re-established at every power-up. A programmable shift register then corrects
coarse delays in whole samples. The 250--500~MHz band lies in the second Nyquist
zone, so it folds into the first zone with its spectrum inverted. After the
channel order is reversed, channel 0 corresponds to 1350~MHz.

A polyphase filterbank (PFB) channelizes the band \cite{harris2011}. It uses the
CASPER \texttt{pfb\_fir\_real} and \texttt{fft\_wideband\_real} blocks with
2048 points, 16 taps, and a Hamming window. The PFB gives 1024 channels of
244.14~kHz and a new spectrum every 4.096~$\mu$s. The fringe-stopping block
(Sec.~\ref{pa:sec:fringe}) then corrects the phase of every channel of every
antenna. The correlator follows the FX architecture, in which the signals are Fourier
transformed (F) before they are cross-multiplied (X) \cite{bunton2004}. Ten
multiply--accumulate engines form the four autocorrelations and the six
cross-correlations, with 64-bit accumulators. The reference-antenna beam and the
baseline beam are formed alongside. The results are held in 18 block RAMs
(BRAMs) of 1024 64-bit words: one per autocorrelation, one per beam, and two per
cross-correlation for the real and imaginary parts.

The wide-band products have two readout paths. For continuum, solar, and
imaging work, the correlator integrates for seconds, by default 2~s. The host
polls the accumulation counter every 50~ms through the Raspberry Pi and reads
the 18 BRAMs over 1~Gb Ethernet. This is about 147~kB per integration, or
74~kB\,s$^{-1}$. The same link writes the phase-correction vectors.

Register reads cannot keep up with millisecond integrations, so the transient
mode streams the data over 10~Gb Ethernet instead. The integration is set to 244
spectra, or 0.9994~ms. The six real-valued outputs, the two beams and the four
autocorrelations, are written in parallel into six first-in first-out (FIFO)
buffers at the end of each integration. The Ethernet core accepts one 64-bit
word per clock cycle, so the FIFOs are read in turn. The read enable of FIFO $k$
is the data-valid signal delayed by $1024+1224k$ cycles of the 250-MHz FPGA
clock, for $k=0,\dots,5$. Each read takes 1024 cycles and is followed by a
200-cycle gap, in which the core appends the packet counter, frames the packet,
and sends it. A multiplexer passes the six outputs to the core in turn. Each
spectrum becomes an 8192-byte payload, and a 64-bit counter completes an
8200-byte User Datagram Protocol (UDP) packet. All six packets are sent within
8168 cycles, much less than the 249\,856 cycles of one integration, so the FIFOs
never overflow. The data rate is about 49~MB\,s$^{-1}$. On the host, the counter
modulo six identifies the output, and a gap in the counter marks a dropped
packet.

\subsection{Narrow-band mode}
\label{pa:sec:narrowband}

The 244-kHz wide-band channels are too wide to resolve the H\,\textsc{i} line.
A larger fast Fourier transform (FFT) does not fit on the FPGA, so the narrow-band mode lowers the sample
rate instead. The IF is sampled at 250~MHz by a single ADC chip, without
interleaving. The band lies in the third Nyquist zone and folds to 70~MHz without
inversion. A digital downconverter (DDC) multiplies the real samples by the
cosine and the negative sine of a 70-MHz LO, giving the in-phase and quadrature
components at baseband.

The components are then low-pass filtered and decimated by 16, 32, 64, or 128,
to complex rates of 15.625, 7.8125, 3.90625, or 1.953125~MHz. We call these the
16-, 8-, 4-, and 2-MHz configurations. Decimating in stages needs far fewer
coefficients than a single filter. The 16-MHz configuration decimates by four,
two, and two, through complex rates of 62.5 and 31.25~MHz. The other three first
decimate by 16. The 8-MHz configuration then decimates by two, the 4-MHz
configuration by four, and the 2-MHz configuration by four and then by two
(Table~\ref{pa:tab:decimation}).

\begin{figure}[t]
\centerline{\includegraphics[width=\textwidth]{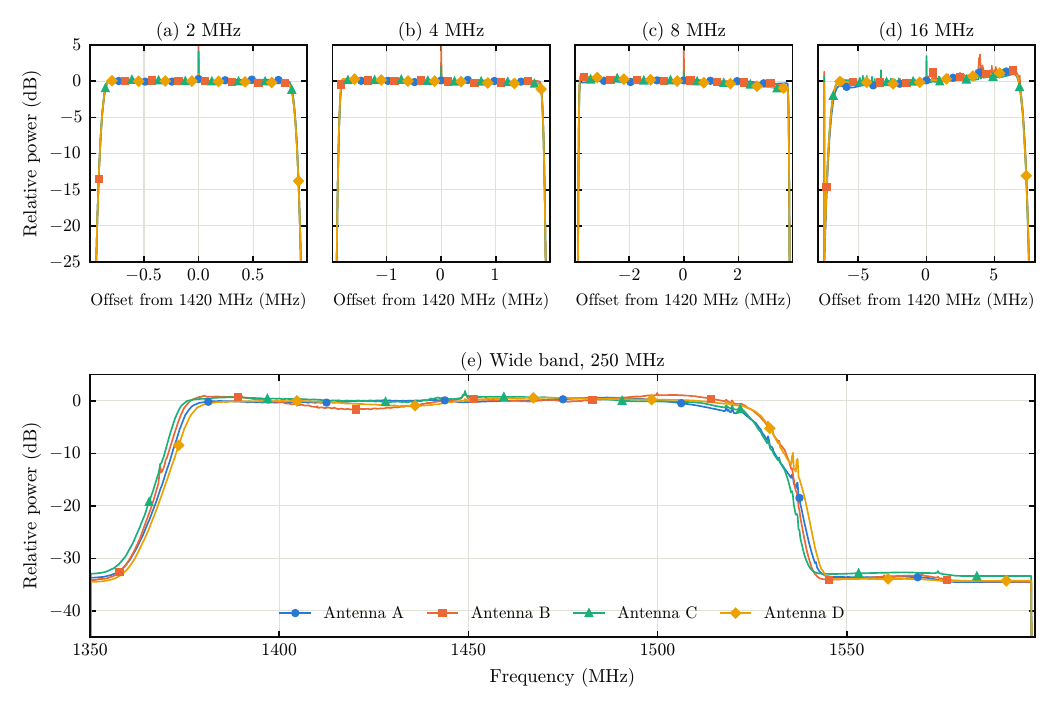}}
\vspace{8pt}
\caption{Measured bandshapes: the median auto-correlation spectrum of each
antenna, relative to its median over the central half of the band. Top: the
2-, 4-, 8-, and 16-MHz configurations of the narrow-band mode, against the
offset from 1420~MHz. Bottom: the 250-MHz band of the wide-band mode. The
antennas were pointed at the ground, except for the 16-MHz spectra, which were
recorded on the sky (Centaurus~A field, 2026-11-01). The spike at 1420.000~MHz
is the 142nd harmonic of the 10-MHz reference; the other narrow spikes are RFI.}
\label{pa:fig:bandshapes}
\alttext{Five panels of relative power in decibels against frequency. Four small
upper panels show flat-topped passbands with steep edges for the 2, 4, 8, and
16 MHz configurations. The wide lower panel shows the wide-band passband, flat
from about 1375 to 1525 MHz and about 33 dB lower outside that range.}
\end{figure}

The finite-impulse-response (FIR) filters of Table~\ref{pa:tab:decimation} were
designed in MATLAB and implemented with the Xilinx FIR Compiler. Every one has a
passband ripple below 0.01~dB. All have a stopband attenuation of 80~dB from the Nyquist frequency of their output. Aliased signals are therefore suppressed by at least 80~dB. Figure~\ref{pa:fig:bandshapes} shows the measured bandshapes. Over the
central 80\% of the band, the passband is flat to within 0.4, 0.6, and 1.3~dB in
the 2-, 4-, and 8-MHz configurations. In the 16-MHz configuration, it rises by up
to about 2~dB toward the upper side of the central 12~MHz and is 3--5~dB down at
$\pm7$~MHz from the center. With twice the bandwidth of the 8-MHz configuration,
the 16-MHz configuration is used for the continuum imaging of
Sec.~\ref{pa:sec:imaging}.

\begin{wstable}[t]
\caption{Decimation filters of the narrow-band mode.}
\label{pa:tab:decimation}
\begin{tabular}{@{}lccccc@{}}
\toprule
Stage & Used in & Input rate (MHz) & Taps & $-3$~dB (MHz) & 80-dB stopband from (MHz) \\
\colrule
$\downarrow4$ & 16~MHz & 250.00 & 112 & 9.93 & 15.99 \\
$\downarrow2$ & 16~MHz & \phantom{0}62.50 & \phantom{0}48 & 8.42 & 11.99 \\
$\downarrow2$ & 16~MHz & \phantom{0}31.25 & \phantom{0}86 & 6.93 & \phantom{0}7.81 \\
$\downarrow16$ & 2, 4, 8~MHz & 250.00 & 282 & 5.37 & \phantom{0}7.81 \\
$\downarrow2$ & 8~MHz & \phantom{0}15.63 & 603 & 3.84 & \phantom{0}3.91 \\
$\downarrow4$ & 2, 4~MHz & \phantom{0}15.63 & 419 & 1.85 & \phantom{0}1.95 \\
$\downarrow2$ & 2~MHz & \phantom{00}3.91 & 107 & 0.87 & \phantom{0}0.98 \\
\botrule
\end{tabular}
\end{wstable}

Channelizing and correlating at these rates on the FPGA would need further clock
domains. Instead, the FPGA sends the complex samples to the host. The real and
imaginary parts of each sample are 32 bits each and form one 64-bit word per
antenna. The decimated samples change only once every 16, 32, 64, or 128 cycles
of the 250-MHz fabric clock. A multiplexer running at the full clock rate therefore
passes the four antenna words to the Ethernet core in four consecutive cycles,
well before the next sample arrives. Each time sample occupies 32~bytes. A
packet holds 256 time samples, an 8192-byte payload, followed by a 64-bit
counter. The 8200-byte packets are sent at 61\,035, 30\,518, 15\,259, or 7629
packets per second, giving data rates of 500, 250, 125, or 62.5~MB\,s$^{-1}$
(4.0, 2.0, 1.0, or 0.5~Gb\,s$^{-1}$).

\subsection{GPU host pipeline}
\label{pa:sec:gpu}

The host receives, channelizes, beamforms, and correlates the narrow-band data
in real time. The work is split across seven Python processes that pass data
through bounded queues. The data are processed in batches of 1~s, so every stage
must finish a batch in less than a second. The receive and unpack processes read
the packets and their counters. A third process detects dropped packets from
gaps in the counters, logs the cyclic-redundancy-check (CRC) error counter of the
network adapter, and writes each batch into one of three shared-memory buffers.
Only the buffer index is passed on to the GPU process.

The GPU channelizes each antenna with a PFB of $P=8$ taps and $N=1024$ channels
\cite{harris2011}.
The prototype filter is a Hann-windowed sinc of length $M=PN$,
\begin{equation}
h[m]=w_{\mathrm{Hann}}[m]\,\mathrm{sinc}\left(\frac{m}{N}-\frac{P}{2}\right),
\qquad m=0,\dots,M-1,
\label{pa:eq:prototype}
\end{equation}
scaled so that its coefficients sum to $N$. The filterbank is oversampled by a
factor of two. The analysis window advances by $S=N/2$ samples between spectra,
so the $k$-th windowed block of antenna $a$ is
\begin{equation}
y_{k,a}[n]=\sum_{p=0}^{P-1}h[pN+n]\,x_a[kS+pN+n],\qquad n=0,\dots,N-1,
\label{pa:eq:pfb}
\end{equation}
and a 1024-point FFT of $y_{k,a}$ gives its spectrum. The last $M-S$ samples of
each batch are carried over to the next, so the windows run continuously across
batch boundaries. 

The GPU then applies phase weights, recomputed every second from the source
position and the instrumental delays and phases (Sec.~\ref{pa:sec:calibration}).
It forms the four autocorrelations, the six visibilities, the reference-antenna
beam, and the baseline beam, which is the squared magnitude of the sum of the
visibilities. An integration process averages three batches by default
and saves the results with UTC and local sidereal time stamps.

In the 8-MHz configuration, the GPU process takes 231--266~ms per 1-s batch,
about a quarter of the time available. With fourfold oversampling, the GPU time
approached 1~s and packets were dropped, so twofold oversampling is used. The
bounded queues make a slow stage hold back its producer, instead of letting a
backlog grow in host memory. The remaining packet loss originates in the network
link. Dropped packets coincided one for one with CRC errors in the network
adapter, which occur intermittently after the FPGA is programmed. The FPGA is
therefore reprogrammed until both counters stay at zero before an observation.
In a clean run of 6.9~million packets, one packet was lost.

For the 16-MHz configuration, the filterbank is extended to $N=4096$
channels, 3.81~kHz wide, and the batch shortened to 0.5~s. Every per-batch array
then keeps the size it has in the 8-MHz configuration, so the GPU and memory load
are unchanged and the stages simply run twice as often. In the three imaging
tracks in this configuration (Sec.~\ref{pa:sec:imaging}), of about
$1.1\times10^{9}$ packets each, 7 and 13 were lost on 2026-10-29 and
2026-10-30, and 129 on 2026-10-28, 128 of them in a single batch.

\section{Delay and Phase Calibration}
\label{pa:sec:calibration}

\subsection{Signal model}
\label{pa:sec:model}

For a baseline between antennas $i$ and $j$ observing a point source in
direction $\hat{\mathbf{s}}$, the phase of the cross-power spectrum at frequency
$f$ and time $t$ is \cite{thompson2017}
\begin{equation}
\phi_{ij}(f,t)=2\pi f\left[\tau_{g,ij}(t)+\tau_{\mathrm{inst},ij}\right]+\phi_{0,ij},
\qquad
\tau_{g,ij}(t)=\frac{\mathbf{b}_{ij}\cdot\hat{\mathbf{s}}(t)}{c},
\label{pa:eq:phase}
\end{equation}
where $\mathbf{b}_{ij}$ is the baseline vector, $\tau_{g}$ is the geometric
delay, $\tau_{\mathrm{inst}}$ is the instrumental delay, and $\phi_{0}$ is the
instrumental phase offset. A common noise source injected into the receivers
has no geometric delay, so it measures $\tau_{\mathrm{inst}}$ and $\phi_0$
directly. A fixed transmitter has a constant, known geometric delay. A celestial
source has a geometric delay that changes with time.

How the instrumental terms behave depends on the mode. In the narrow-band mode,
all four inputs are digitized by one ADC chip, so the instrumental delays and
phases are fixed by the hardware. In the wide-band mode, the alignment of the
two interleaved chips changes at every power-up, so the instrumental terms must
be measured again each time. The wide-band mode is also more sensitive to delay
errors: a residual delay of 1~ns changes the phase by 1.6~rad across 250~MHz,
but by only 0.05~rad across 8~MHz.

\subsection{Delay estimation}
\label{pa:sec:delay}

We use two delay estimators. The first fits a straight line to the unwrapped
phase \cite{itoh1982} across the band,
\begin{equation}
\phi(f)=2\pi f\tau+\phi_0,
\label{pa:eq:slope}
\end{equation}
whose slope gives the total delay $\tau$. Only the flat part of the passband is
used: 1375--1525~MHz in the wide-band mode, and the central 7.5~MHz
(1416.25--1423.75~MHz) of the 8-MHz configuration.

The second estimator finds the peak of the delay spectrum, the inverse FFT (IFFT)
of the cross-power spectrum $V(f_k)$ \cite{schwab1983,parsons2009},
\begin{equation}
D(\tau_n)=\sum_{k}V(f_k)\,e^{\,j2\pi f_k\tau_n}.
\label{pa:eq:delayspec}
\end{equation}
It needs no phase unwrapping. In the 8-MHz configuration, the lag bins are
$1/(N\Delta f)=128$~ns apart, two orders of magnitude coarser than the delays to
be measured. The spectrum is therefore zero-padded to $N_{\mathrm{pad}}=2^{20}$
points before the transform, which samples $D$ on a 0.125-ns grid
\cite{gong2024}. The peak is then refined by a parabola through the peak bin
$n_0$ and its two neighbors,
\begin{equation}
\tau=\tau_{n_0}+\frac{1}{2}\,
\frac{|D_{n_0-1}|-|D_{n_0+1}|}{2|D_{n_0}|-|D_{n_0-1}|-|D_{n_0+1}|}\,
\delta\tau_{\mathrm{pad}},
\label{pa:eq:parabola}
\end{equation}
where $\delta\tau_{\mathrm{pad}}=1/(N_{\mathrm{pad}}\Delta f)$. Zero padding
does not improve the intrinsic resolution, about $1/B\approx130$~ns for a
7.5-MHz window. It interpolates the delay spectrum, so that the center of the
broad peak can be located to a small fraction of its width at high
signal-to-noise ratio. For delays much smaller than $1/B$, the peak position
also depends on the amplitude of the passband, whereas the phase slope depends
only on the phase. Comparing the two methods therefore estimates the systematic
uncertainty of the delay.

\subsection{Fringe stopping}
\label{pa:sec:fringe}

The geometric and instrumental terms are removed in real time, before the
signals are combined. For antenna $i$, the applied phase is \cite{thompson2017}
\begin{equation}
\phi_{\mathrm{total},i}(t)=-\frac{2\pi\nu}{c}\left[x_i\,l(t)+y_i\,m(t)+z_i\,n(t)\right]
+\Delta\phi_{\mathrm{inst},i},
\label{pa:eq:fringe}
\end{equation}
where $(x_i,y_i,z_i)$ are the east, north, and up coordinates of the antenna
relative to the reference antenna, $(l,m,n)$ are the direction cosines of the
source, and $\Delta\phi_{\mathrm{inst},i}$ contains the instrumental delay and
phase. The correction is applied as $e^{-j\phi_{\mathrm{total}}}$ to every
frequency channel.

In the wide-band mode, the host computes the phase vector for the whole band
every 2~s and writes it into BRAM on the FPGA. A counter keeps the BRAM address
in step with the streaming FFT output, and a complex multiplier corrects each
channel. The phase factors are stored as 16-bit real and imaginary parts in the
\texttt{fix16\_15} format. Their resolution of $2^{-15}$~rad corresponds to
3.4~ps of delay at 1.4~GHz, so the FPGA arithmetic does not limit the fringe
stopping. In the narrow-band mode, the GPU applies the same correction with
weights updated every second.

\subsection{Narrow-band calibration with a noise source}
\label{pa:sec:noisesource}

A broadband noise source was injected through a power splitter into the four
chains, and the delay of each baseline was measured with both estimators in the
8-MHz configuration. The splitter and its cables are not part of the normal
signal path. Each baseline was therefore measured in three configurations:
forward, with the two cables exchanged at the receiver inputs, and with the two
splitter outputs exchanged (Table~\ref{pa:tab:nbdelays}).

\begin{wstable}[t]
\caption{Narrow-band delays (ns) measured with a common noise source, by the
phase slope and by the peak of the zero-padded inverse FFT, for the three input
configurations. Both use the time-averaged cross spectrum over
1416.25--1423.75~MHz.}
\label{pa:tab:nbdelays}
\begin{tabular}{@{}lcccccc@{}}
\toprule
 & \multicolumn{2}{c}{Forward} & \multicolumn{2}{c}{Terminals reversed} & \multicolumn{2}{c}{Splitter reversed} \\
Baseline & Slope & IFFT & Slope & IFFT & Slope & IFFT \\
\colrule
AB & $\phantom{-}1.009$ & $\phantom{-}0.998$ & $\phantom{-}1.206$ & $\phantom{-}1.293$ & $\phantom{-}1.025$ & $\phantom{-}0.981$ \\
AC & $\phantom{-}1.844$ & $\phantom{-}1.910$ & $\phantom{-}0.345$ & $\phantom{-}0.419$ & $\phantom{-}1.450$ & $\phantom{-}1.548$ \\
AD & $-0.692$ & $-0.806$ & $-1.579$ & $-1.664$ & $\phantom{-}0.038$ & $-0.031$ \\
BC & $\phantom{-}0.771$ & $\phantom{-}0.736$ & $-0.802$ & $-0.692$ & $\phantom{-}0.885$ & $\phantom{-}0.874$ \\
BD & $-0.821$ & $-0.935$ & $-2.753$ & $-2.747$ & $-0.934$ & $-0.818$ \\
CD & $-0.878$ & $-0.882$ & $-2.761$ & $-2.743$ & $-0.877$ & $-0.880$ \\
\botrule
\end{tabular}
\end{wstable}

The two estimators agree to within 0.12~ns for every baseline and configuration.
This sets a systematic uncertainty of about 0.1~ns on the narrow-band delays.
Within a configuration, the phase-slope delays of 36 integrations repeat to
0.01--0.02~ns. Without zero padding, the inverse FFT would report a delay of
zero on every baseline. Exchanging the cables at the inputs changes the delays
by up to about 2~ns, so the calibration path contributes delays of the same order
as the receivers. Such delays matter little in this mode: 2~ns changes the phase
by only about 0.1~rad across 8~MHz. The dominant correction is the constant
phase offset.

\begin{figure}[t]
\centerline{\includegraphics[width=0.85\textwidth]{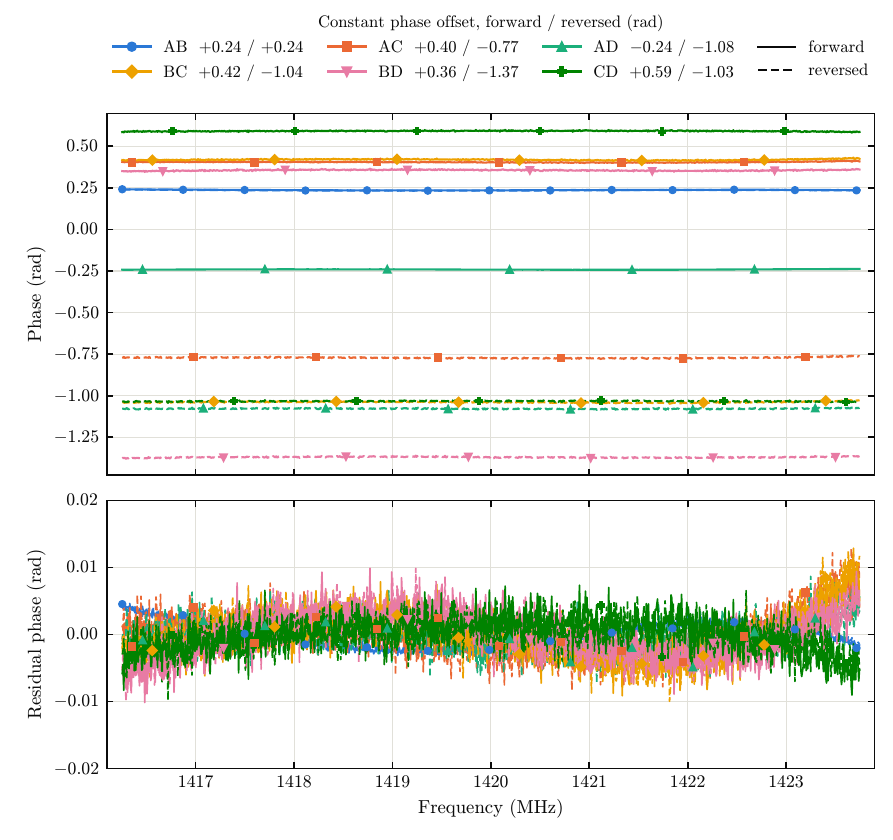}}
\vspace{8pt}
\caption{Narrow-band (8-MHz) calibration with the common noise source, for
the forward (solid) and reversed (dashed) configurations. Top: phase of each
baseline after subtraction of its fitted delay, with the constant phase offset
given in the legend. Bottom: residual phase after subtraction of
the constant offset.}
\label{pa:fig:nbphase}
\alttext{Two panels of phase against frequency for the six baselines. The top
panel shows flat lines at different constant offsets; the bottom panel shows all
residuals flat near zero.}
\end{figure}

After the fitted delays are removed, the residual phase of every baseline is
flat across the band to within about 0.01~rad (Fig.~\ref{pa:fig:nbphase}). The
remaining constant phase offsets range from $-0.24$ to 0.59~rad. All
instrumental delays are below 3~ns, which corresponds to cable-length
differences of less than about 1~m.

\subsection{Wide-band calibration}
\label{pa:sec:startup}

\begin{figure}[t]
\centerline{\includegraphics[width=\textwidth]{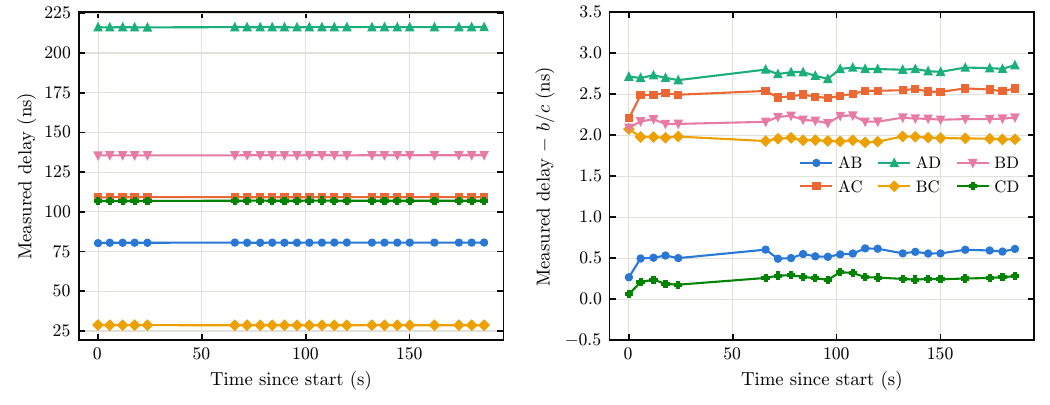}}
\vspace{8pt}
\caption{Wide-band delays measured with a transmitter to the west of the array.
Left: measured delay of each baseline. Right: measured delay minus the geometric
delay $b/c$, which leaves the instrumental delay.}
\label{pa:fig:transmitter}
\alttext{Two panels of delay against time over about 190 seconds for the six
baselines. The left panel shows constant delays of about 29 to 216 ns; the right
panel shows residuals between about 0.1 and 2.9 ns.}
\end{figure}

A laboratory noise-source calibration does not carry over to the next power
cycle of the wide-band mode. The calibration must instead be repeated at start-up
with the antennas connected, using a signal received from outside. A transmitter
was placed to the west of the array, pointing east along the line of the
antennas. For such a source, the geometric delay is simply $b/c$ and does not
change with time. The measured delay minus $b/c$ is the instrumental delay of
that power cycle (Fig.~\ref{pa:fig:transmitter} and
Table~\ref{pa:tab:transmitter}).

\begin{wstable}[t]
\caption{Wide-band delays measured with the transmitter to the west of the
array. The uncertainty is the standard deviation of 23 integrations over about
three minutes.}
\label{pa:tab:transmitter}
\begin{tabular}{@{}lcccc@{}}
\toprule
Baseline & $b$ (m) & Measured delay (ns) & $b/c$ (ns) & Residual (ns) \\
\colrule
AB & 24 & \phantom{0}80.60 $\pm$ 0.07 & \phantom{0}80.06 & 0.54 \\
AC & 32 & 109.24 $\pm$ 0.07 & 106.74 & 2.50 \\
AD & 64 & 216.25 $\pm$ 0.05 & 213.49 & 2.76 \\
BC & \phantom{0}8 & \phantom{0}28.64 $\pm$ 0.03 & \phantom{0}26.69 & 1.96 \\
BD & 40 & 135.61 $\pm$ 0.04 & 133.43 & 2.18 \\
CD & 32 & 106.99 $\pm$ 0.05 & 106.74 & 0.25 \\
\botrule
\end{tabular}
\end{wstable}

The residuals of 0.3--2.8~ns are stable to 0.03--0.07~ns. Because each baseline
delay is the difference of two antenna-based delays, the delays around any
closed triangle of antennas must sum to zero. For the transmitter measurement,
$\tau_{\mathrm{AB}}+\tau_{\mathrm{BC}}-\tau_{\mathrm{AC}}=0.00$~ns and
$\tau_{\mathrm{AC}}+\tau_{\mathrm{CD}}-\tau_{\mathrm{AD}}=-0.02$~ns. The
transmitter therefore gives a fast and precise start-up calibration. It cannot,
however, test the geometric model for sources elsewhere on the sky.

\begin{figure}[t]
\centerline{\includegraphics[width=0.49\textwidth]{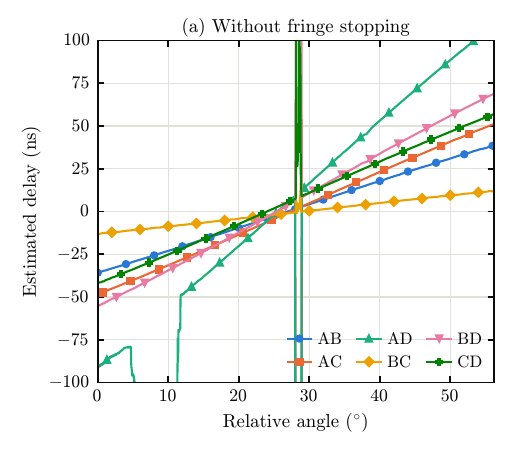}\hfill
\includegraphics[width=0.49\textwidth]{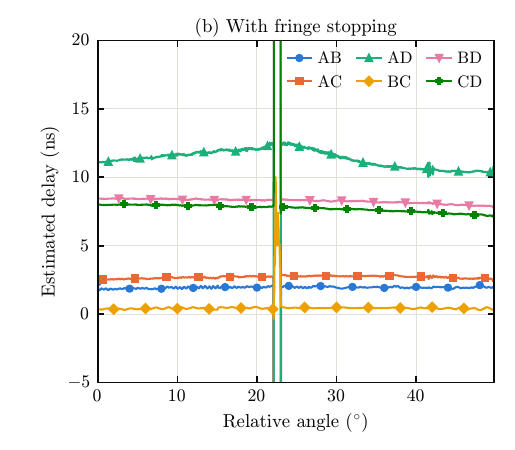}}
\vspace{8pt}
\caption{Wide-band delay of each baseline against the angle through which the
Sun has moved. (a) Left: without fringe tracking, the delay follows the changing
geometric delay. The jumps on AD are phase-unwrapping failures on the 64-m
baseline, which strongly resolves the Sun. (b) Right: with fringe stopping on the
FPGA, the delay stays nearly constant. The brief excursions near meridian transit
occur when the altitude--azimuth mounts slew rapidly near the zenith.}
\label{pa:fig:sundelay}
\alttext{Two panels of estimated delay against relative angle for the six
baselines. In the left panel the delays sweep through tens of nanoseconds; in
the right panel they are flat lines between about 0.5 and 12 ns.}
\end{figure}

The Sun provides that test. Observed for 3.7~h without fringe tracking, the
delays change continuously with the geometric delay, by up to about $\pm100$~ns
on the longest baseline (Fig.~\ref{pa:fig:sundelay}a). A five-parameter fit of
Eq.~(\ref{pa:eq:phase}) to the phase of a separate solar track recovers the
baseline lengths to within 0.4~m of their nominal values. It places the antennas
at about 0, 24.4, 32.5, and 64.2~m. With fringe stopping on the FPGA and the
nominal positions, the delays remain nearly constant over a 50$^{\circ}$ track
(Fig.~\ref{pa:fig:sundelay}b). The short baselines AB, AC, and BC change by less
than 0.07~ns. The baselines to antenna D drift by 0.6~ns (BD), 1.0~ns (CD), and
1.6~ns (AD). The AD drift corresponds to a path error of about 0.5~m, consistent
with an error in the nominal position of antenna D. The extended solar disk,
which the longest baselines resolve, also shifts the phase center of the
visibility.

\section{Commissioning Observations}
\label{pa:sec:observations}

\subsection{Observations and data reduction}
\label{pa:sec:reduction}

The commissioning observations are listed in Table~\ref{pa:tab:obslog}. Only a
single reference load was available: the ground, observed by pointing the
antennas below the horizon, at an assumed temperature of
$T_{\mathrm{cal}}=300$~K. The gain of each output and channel is taken from the
mean ground power $P_{\mathrm{cal}}(f)$ \cite{wilson2009}, and the system temperature of each
channel and integration is
\begin{equation}
T_{\mathrm{sys}}(f,t)=T_{\mathrm{cal}}\,\frac{P_{\mathrm{obs}}(f,t)}{P_{\mathrm{cal}}(f)}.
\label{pa:eq:tsys}
\end{equation}
The spectra are then median-filtered over seven channels to suppress narrow RFI,
cropped to the flat part of the passband, and, for line observations,
baseline-subtracted with a third-order polynomial fitted outside the line. For
interferometric analyses, each cross-power spectrum $C_{ij}$ is normalized by
the autocorrelations to give the coherence
$|V_{ij}|=|C_{ij}|/\sqrt{P_iP_j}$ \cite{thompson2017}.

\begin{wstable}[t]
\caption{Commissioning observations. Times are UTC.}
\label{pa:tab:obslog}
\begin{tabular}{@{}llllc@{}}
\toprule
Mode & Target & Date & Start & Duration \\
\colrule
Narrow band, 8~MHz & Galactic H\,\textsc{i} & 2026-08-07 & 16:11 & 816~s \\
Narrow band, 4~MHz & Galactic H\,\textsc{i} & 2026-08-07 & 18:22 & 270~s \\
Narrow band, 2~MHz & Galactic H\,\textsc{i} & 2026-08-07 & 18:49 & 495~s \\
Narrow band & Solar transit (beam) & 2026-08-10 & 07:07 & 2.3~h \\
Wide band & Solar visibilities & 2026-08-11 & 09:19 & 45~min \\
Narrow band, 16~MHz & Imaging, $l=333^{\circ}$ field & 2026-10-28 & 07:25 & 5.1~h \\
Narrow band, 16~MHz & Same, phase center 1$^{\circ}$ north & 2026-10-29 & 07:21 & 5.1~h \\
Narrow band, 16~MHz & Imaging, Centaurus~A & 2026-10-30 & 04:46 & 5.0~h \\
\botrule
\end{tabular}
\end{wstable}

\subsection{Beam pattern from a solar transit}
\label{pa:sec:beam}

The beam was measured by letting the Sun drift through the fixed beam of the
antennas. The antennas were pointed due north at an elevation of 54.1$^{\circ}$,
the elevation of the Sun at transit, and the array was recorded in the
narrow-band mode for 2.3~h in 3-s integrations. The Sun passed within
0.24$^{\circ}$ of the pointing direction. A single channel at 1412.0~MHz, the
in-band channel least affected by RFI, was used. 

\begin{figure}[t]
\centerline{\includegraphics[width=0.8\textwidth]{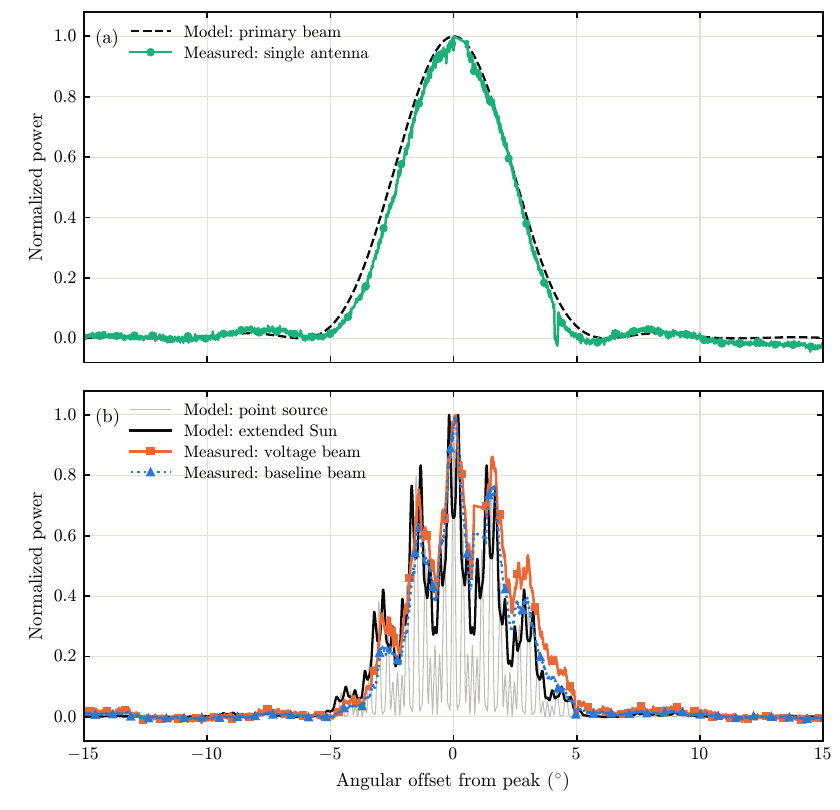}}
\vspace{8pt}
\caption{Simulated and measured beams of the MSA at 1412~MHz. (a) Solar drift-scan
response of a single antenna compared with the primary beam of a uniformly
illuminated 2.4-m dish, convolved with the solar model of Section~\ref{pa:sec:sun}
(diameter 29.2$^{\prime}$, limb brightened). (b) Drift-scan responses of the
reference-antenna (voltage) beam and the baseline (correlator) beam compared with the
simulated array beam of Eq.~(\ref{pa:eq:beam}) for antennas at 0, 24, 32, and 64~m,
for a point source (grey) and convolved with the same solar model (black). All
profiles are normalized and aligned on their peaks.}
\label{pa:fig:transit}
\alttext{Two stacked panels of normalized power against angular offset from minus
15 to plus 15 degrees. Top: the measured single-antenna curve follows the dashed
model primary beam, a peak about 5 degrees wide with weak sidelobes near plus and
minus 8 degrees. Bottom: the two measured beam curves and the black extended-Sun
model show fringes about 1.5 degrees apart within the primary-beam envelope; the
faint grey point-source model shows many narrow spikes.}
\end{figure}

Figure~\ref{pa:fig:transit} compares the drift-scan profiles of a single antenna and
of the two coherent beams with the simulated beam of Eq.~(\ref{pa:eq:beam}). The
Sun, about 0.5$^{\circ}$ across, is small compared with the primary beam, so the
single-antenna profile traces the primary beam (Fig.~\ref{pa:fig:transit}a).
Its half-power width of 4.94$^{\circ}$ is close to $\lambda/D=5.07^{\circ}$
(Table~\ref{pa:tab:beam}) and to the 5.2$^{\circ}$ of the model primary beam of a
uniformly illuminated 2.4-m dish. The measured beam is slightly narrower than
that of a uniformly illuminated aperture (0.97 against 1.03~$\lambda/D$), and
its first sidelobes are higher ($-15$~dB against $-17.6$~dB). The dishes are offset fed and
have no aperture blockage, so the difference is attributed to the feed
illumination. Both beams show the fringe comb of
Eq.~(\ref{pa:eq:beam}) (Fig.~\ref{pa:fig:transit}b), with fringe spacings of
1.49$^{\circ}$ (reference-antenna beam) and 1.46$^{\circ}$ (baseline beam)
against the predicted 1.52$^{\circ}$. The two beams agree closely, which confirms that
the two implementations of the beamformer are equivalent.

\begin{wstable}[t]
\caption{Measured and predicted beam parameters at 1412~MHz.}
\label{pa:tab:beam}
\begin{tabular}{@{}lcc@{}}
\toprule
Parameter & Measured & Predicted \\
\colrule
Primary-beam half-power width & 4.94$^{\circ}$ & $\lambda/D=5.07^{\circ}$ \\
First sidelobe position & $-7.2^{\circ}$, $+8.0^{\circ}$ & $\pm8.3^{\circ}$ \\
First sidelobe level & $-15$~dB & $-17.6$~dB \\
Fringe spacing, reference-antenna beam & 1.49$^{\circ}$ & $\lambda/8\,\mathrm{m}=1.52^{\circ}$ \\
Fringe spacing, baseline beam & 1.46$^{\circ}$ & $\lambda/8\,\mathrm{m}=1.52^{\circ}$ \\
\botrule
\end{tabular}
\end{wstable}

\subsection{Galactic neutral hydrogen}
\label{pa:sec:hi}

\begin{figure}[t]
\centerline{\includegraphics[width=\textwidth]{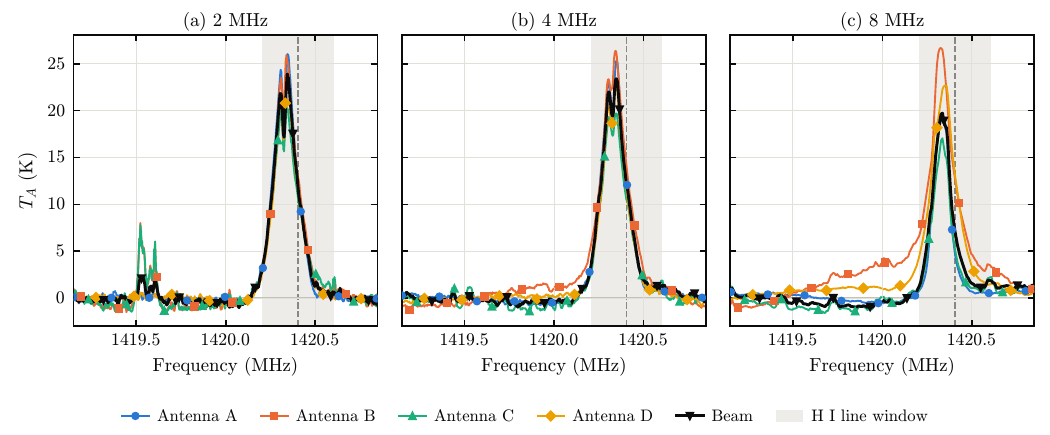}}
\vspace{8pt}
\caption{Line antenna temperature of Galactic H\,\textsc{i} toward the Galactic
Center for the four antennas and the beam in the (a) 2-MHz, (b) 4-MHz, and
(c) 8-MHz configurations. All panels show the same 1.7-MHz window around the
line. The shaded region is the line window. In (a), the weaker features near
1419.5--1419.6~MHz, mainly in antennas B and C, are wider than the median
filter and were retained.}
\label{pa:fig:hi}
\alttext{Three side-by-side panels of antenna temperature against frequency
from 1419.1 to 1420.9 MHz, with a shared vertical axis. In the 2-MHz and 4-MHz
panels, all five curves show a double-peaked line of about 20 to 26 K near
1420.3 MHz. The 2-MHz panel also shows smaller spikes near 1419.5 MHz. In the
8-MHz panel, the line is single peaked, the beam peaks near 20 K, and antenna
B has a broad wing on the low-frequency side.}
\end{figure}

Galactic H\,\textsc{i} toward the Galactic Center was observed in the 2-, 4-,
and 8-MHz configurations, each with a ground calibration. The line is
detected strongly by every antenna and by the beam (Fig.~\ref{pa:fig:hi}). In
the 2-MHz configuration, the profile is double peaked, with components near
1420.31 and 1420.35~MHz from two velocity components along the line of sight.
The peak frequencies of the four antennas and the beam agree within 35~kHz.

\begin{wstable}[t]
\caption{Measured H\,\textsc{i} line parameters for the 2-, 4-, and 8-MHz
configurations.}
\label{pa:tab:hi}
\begin{tabular}{@{}lccc@{}}
\toprule
Parameter & 2~MHz & 4~MHz & 8~MHz \\
\colrule
Decimation factor & 128 & 64 & 32 \\
Channel width (kHz) & 1.907 & 3.815 & 7.629 \\
Duration (s) & 498 & 270 & 816 \\
$T_{\mathrm{sys}}$, beam (K) & 241 & 242 & 233 \\
Peak $T_A$ (K) & 23.9 & 23.4 & 19.7 \\
Line FWHM (kHz) & 139 & 149 & \phantom{0}99 \\
$v_{\mathrm{topo}}$ (km\,s$^{-1}$) & $+12.8$ & $+12.4$ & $+14.8$ \\
\botrule
\end{tabular}
\end{wstable}

Table~\ref{pa:tab:hi} compares the three configurations. The velocities are
topocentric, $v_{\mathrm{topo}}=c\,(f_0-f)/f_0$, where $f$ is the peak frequency
and $f_0$ the H\,\textsc{i} rest frequency. No correction to the local standard
of rest (LSR) was applied. On this date the correction is about
$-12$~km\,s$^{-1}$, so the LSR velocities lie within a few km\,s$^{-1}$ of zero,
as expected for gas toward the Galactic Center. The 2-MHz and 4-MHz
observations, made 27 minutes apart, agree closely. Their velocities differ by
0.4~km\,s$^{-1}$, and their beam system temperatures by 1~K. This agreement supports the single-point
ground calibration and shows stable receiver performance across the two
bandwidths. The 8-MHz observation shows a narrower line, with a full width at half maximum
(FWHM) of 99~kHz, and a higher velocity.

The interferometric data constrain the angular structure of the emission. For
each baseline, the coherence spectrum was averaged over the line and over the
observation after subtraction of a polynomial continuum. Only the shortest
baseline, BC, shows a significant line excess: 3.7$\sigma$ in the 4-MHz data and
4.1$\sigma$ when the three datasets are combined. The emission is therefore
smooth on the scales of 11$^{\prime}$ to about 0.5$^{\circ}$ sampled by the
baselines of 24~m and longer, with structure on scales approaching 1.5$^{\circ}$.
This is expected for emission that fills much of the primary beam, since most of
its flux lies at spatial frequencies below those sampled by the array.

\subsection{Solar angular diameter}
\label{pa:sec:sun}

The Sun was observed with the wide-band correlator for 45 minutes in 2-s
accumulations, as a drift scan without fringe tracking. Without tracking, the
phase of each baseline rotates within an accumulation, and the measured amplitude
oscillates as the source moves in and out of coherence. The peak amplitude over
the 919 accumulations was therefore taken as the least-decorrelated estimate in
each channel of the usable band, 1390--1515~MHz. Over this band, the six
baselines sample $u=37$ to 324 wavelengths, from short spacings through the
first null of the solar visibility.

\begin{figure}[t]
\centerline{\includegraphics[width=0.8\textwidth]{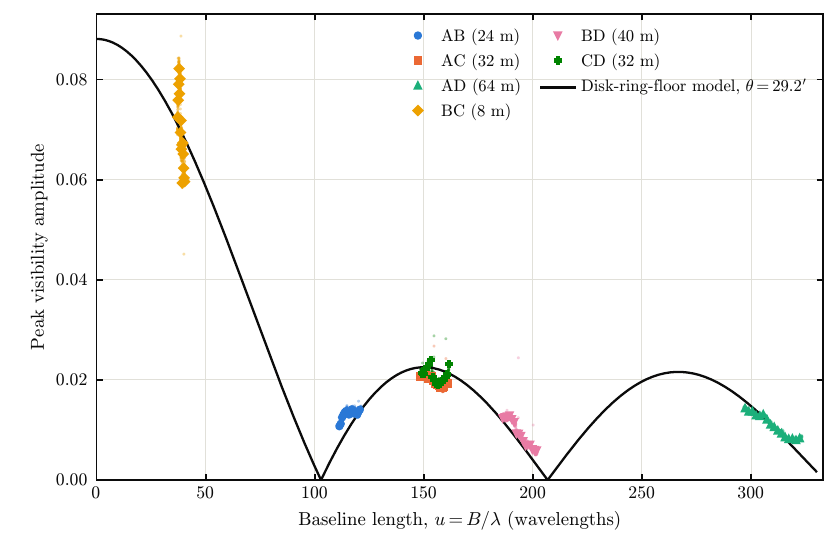}}
\vspace{8pt}
\caption{Peak solar visibility amplitude against baseline length in
wavelengths for the six baselines, with the fitted disk--ring--floor model of
Eq.~(\ref{pa:eq:sunmodel}). The fitted angular diameter is 29.2$^{\prime}$.}
\label{pa:fig:sun}
\alttext{Visibility amplitude against baseline length in wavelengths from about
37 to 324, with measured points for each baseline and a fitted model curve that
falls to a null and rises into a secondary lobe.}
\end{figure}

A uniform disk of diameter $\theta$ has the visibility
$V_{\mathrm{disk}}(u)=2J_1(\pi\theta u)/(\pi\theta u)$. A fit of this model gave
$\theta=32.9^{\prime}$ but underestimated the visibility beyond the first null by
a factor of 1.9--3. The Sun is limb brightened at decimetric wavelengths
\cite{dulk1985}, so we added a thin ring of the same diameter, with visibility
$J_0(\pi\theta u)$, and a small unresolved component,
\begin{equation}
V(u)=A_0\left\{\left(1-f_{\mathrm{floor}}\right)
\left[f_{\mathrm{disk}}V_{\mathrm{disk}}(u)+\left(1-f_{\mathrm{disk}}\right)J_0(\pi\theta u)\right]
+f_{\mathrm{floor}}\right\},
\label{pa:eq:sunmodel}
\end{equation}
where $A_0$ absorbs the overall amplitude scale of the coherence. A joint fit to
all six baselines gives $\theta=29.2^{\prime}\pm0.02^{\prime}$ (statistical),
$f_{\mathrm{disk}}=0.27$, and $f_{\mathrm{floor}}=0.033$
(Fig.~\ref{pa:fig:sun}). The RMS residual falls from 0.0080 for the uniform disk
to 0.0039 with the ring and 0.0033 with the unresolved component. The fitted
diameter is about 7\% below the optical value of 31.5$^{\prime}$ on that date.

\subsection{Earth-rotation synthesis imaging}
\label{pa:sec:imaging}

Three 5-h tracks in the 16-MHz configuration tested the array as an imaging
instrument (Table~\ref{pa:tab:obslog}). Two observed a field on the Galactic
plane at $l=333.3^{\circ}$, $b=0^{\circ}$ (RA
$16^{\mathrm{h}}20^{\mathrm{m}}00.7^{\mathrm{s}}$, Dec
$-50^{\circ}08^{\prime}33^{\prime\prime}$, J2000). This field transits at an
elevation of 60$^{\circ}$ and contains the H\,\textsc{ii} regions of the RCW~106
complex \cite{rodgers1960}. The third track observed Centaurus~A, centered on its
nucleus at RA $13^{\mathrm{h}}25^{\mathrm{m}}27.6^{\mathrm{s}}$, Dec
$-43^{\circ}01^{\prime}09^{\prime\prime}$ \cite{israel1998}. The antennas
tracked the field above an elevation of 49$^{\circ}$, using a pointing model
fitted to solar cross-scans, and all four were on the field together for
4.3--5.0~h. The GPU fringe-stopped the visibilities toward a fixed phase center,
with antenna positions and instrumental delays fitted to a solar track the day
before the first run. The correlations were integrated for 2~s.

The visibilities were normalized to coherence (Sec.~\ref{pa:sec:reduction}) and
averaged to 256 channels of 61~kHz across 1412.2--1427.8~MHz. Channels affected
by RFI were flagged, together with the Galactic H\,\textsc{i} band,
1420.10--1421.15~MHz. Each antenna was flagged while its beam was more than
1$^{\circ}$ from the field. The correlations also contain receiver cross-talk.
Fringe-stopped dwells on the Galactic plane showed it at a coherence of
0.006--0.05 on BC and 0.001--0.015 on the other baselines, up to 100 times the
signal of the field. Before fringe stopping, the cross-talk is constant while the
sky signal rotates. It was therefore removed by subtracting a 40-min running
mean of the visibilities in that frame. A baseline was also flagged while the
fringe rate of the Sun, 31$^{\circ}$--46$^{\circ}$ from the fields, fell within
the range of fringe rates of the field itself. At other times, the response to
the Sun in the far sidelobes rotates against the field and averages out.

The antenna phases cannot be transferred from the solar observations. A single
track leaves the position of each antenna along the Earth's axis degenerate with
its phase offset. An error $\delta r$ in that position changes the phase between
declinations $\delta_1$ and $\delta_2$ by
$2\pi\,\delta r\,(\sin\delta_1-\sin\delta_2)/\lambda$, which is about
90$^{\circ}$ per 10~cm between the Sun at $-13^{\circ}$ and a field at
$-50^{\circ}$. The system equivalent flux densities (SEFDs), measured from solar
on--off ratios for antennas A to C, are 0.30--0.44~MJy, so few compact sources
can phase the array in a short scan. The phases were therefore solved on the
field itself. A grid search found the constant phase of each antenna (antenna A
fixed at zero) that maximizes the peak of the dirty image within 3$^{\circ}$ of
the center. Phase self-calibration \cite{cornwell1981} against a CLEAN model
\cite{hogbom1974} then followed slow changes, with solutions every 40~min for the
Galactic field and every 10~min for Centaurus~A.

The phases were solved and the images formed on the five baselines of 24~m and
longer. The 8-m baseline BC was left out because of its cross-talk. The array is an east--west line, and the fields were tracked for
about $\pm2.5$~h from transit, so the clean beam is elongated:
27$^{\prime}$--28$^{\prime}$ north--south by 6.5$^{\prime}$--6.6$^{\prime}$
east--west.

\begin{figure}[t]
\centerline{\includegraphics[width=\textwidth]{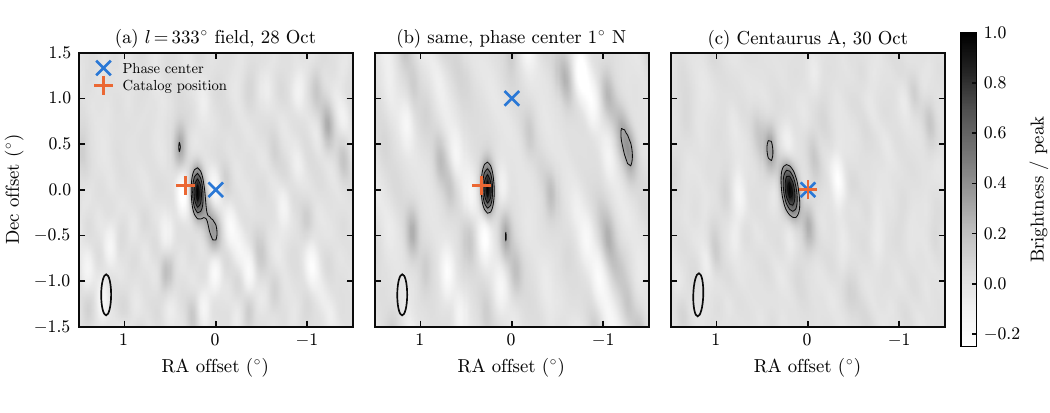}}
\vspace{8pt}
\caption{CLEAN-restored images from the three synthesis tracks in the 16-MHz
configuration, made from the baselines of 24~m and longer. Each image is
normalized to its peak and has contours at 0.3, 0.5, 0.7, and 0.9 of the peak.
East is to the left, and the ellipses show the clean beams. (a) The
Galactic-plane field at $l=333.3^{\circ}$, $b=0^{\circ}$ on 2026-10-28, and (b)
the same field on 2026-10-29 with the phase center ($\times$) moved 1$^{\circ}$
north. Offsets are from the pointing center of the antennas, and $+$ marks the
nominal position of G333.6$-$0.2. (c) Centaurus~A on 2026-10-30. Offsets are from
the nucleus ($+$), which was also the phase center. No primary-beam correction is
applied.}
\label{pa:fig:images}
\alttext{Three grayscale image panels, each 3 degrees across. In panels a and b,
a single compact source, elongated north--south, lies about 0.2 degrees east of
the pointing center and a little west of the plus sign marking G333.6-0.2. In
panel b, the phase-center marker is 1 degree north of the source. In panel c,
Centaurus A is an elongated source 0.2 degrees east of the nucleus marker, with a
weaker peak about 0.6 degrees to the northeast.}
\end{figure}

\begin{wstable}[t]
\caption{Brightest source in each synthesis image. The offsets are from the
catalog position, with $\Delta\alpha\cos\delta$ positive to the east. For
G333.6$-$0.2, this is the nominal position from its Galactic name
($l=333.6^{\circ}$, $b=-0.2^{\circ}$; RA $16^{\mathrm{h}}22^{\mathrm{m}}05^{\mathrm{s}}$,
Dec $-50^{\circ}05.6^{\prime}$), which is uncertain by a few arcminutes. The peak
is the coherence of the restored image.}
\label{pa:tab:images}
\begin{tabular}{@{}lccccc@{}}
\toprule
Track & Phase center Dec & Peak RA, Dec (J2000) & $\Delta\alpha\cos\delta$, $\Delta\delta$ & Peak & Clean beam \\
\colrule
$l=333^{\circ}$, 2026-10-28 & $-50^{\circ}08.6^{\prime}$ & $16^{\mathrm{h}}21^{\mathrm{m}}15.7^{\mathrm{s}}$, $-50^{\circ}10.5^{\prime}$ & $-7.9^{\prime}$, $-4.9^{\prime}$ & $2.4\times10^{-5}$ & $26.9^{\prime}\times6.5^{\prime}$ \\
$l=333^{\circ}$, 2026-10-29 & $-49^{\circ}08.6^{\prime}$ & $16^{\mathrm{h}}21^{\mathrm{m}}40.6^{\mathrm{s}}$, $-50^{\circ}08.5^{\prime}$ & $-3.9^{\prime}$, $-2.9^{\prime}$ & $3.0\times10^{-5}$ & $27.0^{\prime}\times6.5^{\prime}$ \\
Centaurus~A, 2026-10-30 & $-43^{\circ}01.2^{\prime}$ & $13^{\mathrm{h}}26^{\mathrm{m}}33.3^{\mathrm{s}}$, $-43^{\circ}01.1^{\prime}$ & $+12.0^{\prime}$, $\phantom{-}0.0^{\prime}$ & $7.1\times10^{-5}$ & $28.3^{\prime}\times6.6^{\prime}$ \\
\botrule
\end{tabular}
\end{wstable}

Each track of the Galactic field shows one source (Fig.~\ref{pa:fig:images}a,b
and Table~\ref{pa:tab:images}). Its declination agrees with that of
G333.6$-$0.2, an H\,\textsc{ii} region in RCW~106, to within
3$^{\prime}$--5$^{\prime}$, a fifth of the north--south beam. Its right
ascension lies 4$^{\prime}$--8$^{\prime}$ to the west. The source appears in both
halves of the data when they are split by time, by frequency, or into alternate
30-s blocks. The differences between the halves measure the noise, against which
the source is detected at 6--11$\sigma$ in each track.

G333.6$-$0.2 lies within 3$^{\prime}$ of the first phase center in declination.
A signal tied to the phase center, for example by residual cross-talk or by the
calibration, would therefore be hard to tell from the source. For the second
track, the antennas tracked the same field, but the phase center of the recorder
was moved 1$^{\circ}$ north (Fig.~\ref{pa:fig:images}b). The source stayed at its
sky position, within 2$^{\prime}$ in declination of the first track. Nothing
within 0.25$^{\circ}$ in declination of the new phase center exceeds 0.26 of
its peak.

Centaurus~A is detected at 50 times the rms of the restored image more than
1$^{\circ}$ from the peak, an rms that includes the sidelobes and calibration
errors (Fig.~\ref{pa:fig:images}c). Its inner lobes, about 10$^{\prime}$ across
\cite{israel1998}, are only partly resolved by the beam. The peak lies at the
declination of the nucleus, within one 2$^{\prime}$ pixel, and 12$^{\prime}$
east of it, or 1.8 east--west beams. A second peak, 35$^{\prime}$ to the
northeast at 0.35 of the main peak, lies in the direction of the North Middle
Lobe. The giant outer lobes, several degrees across, are resolved out on these
baselines.

Because the position of Centaurus~A is known, its offset shows how well
self-calibration fixes the east--west position. The grid search determines the
antenna phases only up to a phase gradient along the array, which shifts the
image east or west. Only the rotation of the projected baselines during the
track and the 1\% fractional bandwidth constrain this shift. The right-ascension
offsets of G333.6$-$0.2 are within the 12$^{\prime}$ found for Centaurus~A. Its
declination is therefore measured, but its right ascension is not.

The amplitudes are coherences, and the flux-density scale is not yet
established. With the SEFDs above, the peak of Centaurus~A, $7.1\times10^{-5}$,
corresponds to 21--31~Jy\,beam$^{-1}$. The peaks of G333.6$-$0.2,
2.4--$3.0\times10^{-5}$, correspond to 7--13~Jy\,beam$^{-1}$. The inner lobes
and core of Centaurus~A have a flux density of 215~Jy at 1415~MHz
\cite{israel1998}, so the measured amplitude is 7--10 times too low.

\section{Discussion}
\label{pa:sec:discussion}

The most important limitation is the forest around the array. It restricts the
sky to declinations of about $+10^{\circ}$ to $-50^{\circ}$, which excludes most
standard flux-density calibrators. It also attenuates sources near the tree
line, and the warm foliage in the beam raises the system temperature. All the
H\,\textsc{i} observations were made at elevations of 60$^{\circ}$--79$^{\circ}$,
well clear of the trees. The 5$^{\circ}$ primary beam can intercept the canopy
even when the pointing is a few degrees above it. To the southwest, at azimuths
of 207$^{\circ}$--225$^{\circ}$, the tree line lies at about
51$^{\circ}$--57$^{\circ}$. The synthesis tracks end there at an elevation of
49$^{\circ}$, yet their source amplitudes are highest at the ends of the tracks
(Sec.~\ref{pa:sec:imaging}). The strong detection of the Sun at an elevation of
54$^{\circ}$ to the north likewise shows that the canopy attenuates rather than
blocks the signal.

Other limitations remain. The temperature scale rests on a single ground
reference, and the flux-density scale on solar on--off measurements of the SEFD.
Centaurus~A, the brightest extragalactic source in the observable sky, came out
7--10 times
below the expected flux density of its inner lobes, so it cannot yet calibrate
the array. The amplitudes of all three synthesis tracks drop near transit. Offset
dwells rule out the pointing of antenna D as the cause, but the other antennas
have not been tested at these positions. With the antenna phases solved on the
field itself, the east--west position of a single dominant source is uncertain
by about 12$^{\prime}$. Receiver cross-talk on the 8-m baseline BC, with a coherence of up
to 0.05, keeps the shortest spacing out of the images. Mobile-satellite downlinks
at 1520--1540~MHz, radiolocation services below 1400~MHz, and intermittent
broadband interference affect the band. Antenna~B has about 6~dB less gain than
the others. The receivers record one polarization, and the east--west array
samples only five spacings. Earth rotation gives a north--south beam of only
27$^{\prime}$--28$^{\prime}$ at declinations of $-43^{\circ}$ to $-50^{\circ}$,
and no north--south resolution near the celestial equator.

The planned improvements follow from these limitations. Clearing the trees to
the north and south would extend the sky coverage, remove the foliage
attenuation, and allow longer tracks for Earth-rotation synthesis. A switched
noise source in each chain would allow continuous gain monitoring, and bright
sources within the observable range, such as Hydra~A, Pictor~A, and 3C~273,
would provide flux-density calibration. Offset dwells on antennas A to C, as
made for antenna D, would show whether their pointing contributes to the low
amplitudes near transit. A compact source of known position in the field, or one observed
in alternation with it, would fix the east--west positions of the images.
Locating and suppressing the coupling between antennas B and C would return the
shortest spacing to the images. The fitted antenna positions should
reduce the residual delays on the baselines to antenna D.
A real-time transient search on the GPU, dual-polarization receivers, antennas
with north--south offsets, and a hydrogen-maser reference for very-long-baseline
interferometry with the AVN would extend the science reach of the array.

\section{Conclusions}
\label{pa:sec:conclusions}

We have converted four decommissioned 2.4-m satellite-communication dishes into
a working L-band interferometer and beamformer at the former MRT site. The
receiver combines a two-stage superheterodyne front end, a GPS-disciplined LO
shared by the four chains, and a dual-mode digital back end on a CASPER SNAP
board with a GPU host. The wide-band mode provides 1024 channels across 250~MHz
with integrations from seconds down to 1~ms. The narrow-band mode provides
channels of 1.9--7.6~kHz for H\,\textsc{i} spectroscopy, processed in real time
on the GPU.

The instrumental delays were calibrated in both modes. A noise source gives the
fixed narrow-band delays to about 0.1~ns. A transmitter on the array axis
recalibrates the wide-band delays at every start-up to better than 0.1~ns, and
fringe stopping on the FPGA holds the residual delays within 1.6~ns over a
50$^{\circ}$ solar track. The commissioning observations confirm the predicted
beam, detect Galactic H\,\textsc{i} consistently in three configurations, and
measure the solar diameter from the visibilities. Earth-rotation synthesis with
the antenna phases self-calibrated on the field images Centaurus~A at 50 times
the noise and at its catalog declination. A second track with the phase center
moved by 1$^{\circ}$ confirms the detection of G333.6$-$0.2. The east--west
positions and the flux scale of the images still need an external reference.
The tree cover around the
site is the main limitation, and clearing it is the most important next step.
These results re-establish radio astronomical observations at the MRT site and
provide a platform for training and for H\,\textsc{i}, solar, imaging, and
transient studies.

\section*{Acknowledgments}
The research reported in this paper is supported by the Newton
Fund project, DARA (Development in Africa with Radio Astronomy)
phase 3, and awarded by the UK Science and Technology Facilities
Council (STFC) - grant reference ST/Y006100/1.
The Titan V used for this research was donated by the NVIDIA Corporation.

\section*{ORCID}
\noindent Paul Akumu -- \url{https://orcid.org/0009-0007-2542-3957}

\end{document}